\documentclass[aps,prd,reprint,superscriptaddress,amsmath,amssymb,nofootinbib]{revtex4-2}
\usepackage[T1]{fontenc}
\usepackage{graphicx,booktabs,xcolor,microtype}
\usepackage[colorlinks=true,linkcolor=blue,citecolor=blue,urlcolor=blue]{hyperref}
\usepackage[capitalise,noabbrev]{cleveref}
\hypersetup{pdftitle={Super-light sterile neutrinos with 207 days of JUNO data}}
\crefname{equation}{Eq.}{Eqs.}\Crefname{equation}{Eq.}{Eqs.}
\creflabelformat{equation}{(#2#1#3)}
\crefname{figure}{Fig.}{Figs.}\Crefname{figure}{Fig.}{Figs.}
\crefname{table}{Table}{Tables}\Crefname{table}{Table}{Tables}
\crefname{section}{Sec.}{Secs.}\Crefname{section}{Sec.}{Secs.}
\newcommand{\FitThree}{173.02}
\newcommand{\FitThreeSsIO}{0.298}
\newcommand{\FitThreeDm}{7.39}
\newcommand{\FitNO}{173.71}
\newcommand{\FitGain}{5.1}
\newcommand{\FitThreshold}{0.89}
\newcommand{\EdgeFull}{0.063}
\newcommand{\EdgeLo}{0.01}
\newcommand{\EdgeHi}{0.03}
\newcommand{\BranchSmall}{0.02}
\newcommand{\sts}{\sin^2\theta_{14}}
\newcommand{\sDB}{s^2_{\rm DB}}
\newcommand{\sJN}{s^2_{\rm JN}}
\newcommand{\eVsq}{\ensuremath{\,\mathrm{eV}^2}}
\begin{document}
\title{Super-light sterile neutrinos with 207 days of JUNO data}

\author{Pedro C. de Holanda}
\affiliation{Instituto de F\'isica Gleb Wataghin, Universidade Estadual de Campinas,
Rua S\'ergio Buarque de Holanda 777, Campinas, SP, Brazil}
\author{Marcos F. Miranda}
\affiliation{Instituto de F\'isica Gleb Wataghin, Universidade Estadual de Campinas,
Rua S\'ergio Buarque de Holanda 777, Campinas, SP, Brazil}
\author{Guilherme A. Nogueira}
\affiliation{Instituto de F\'isica Gleb Wataghin, Universidade Estadual de Campinas,
Rua S\'ergio Buarque de Holanda 777, Campinas, SP, Brazil}
\affiliation{PRISMA$^{++}$ Cluster of Excellence, Johannes Gutenberg University Mainz,
55099 Mainz, Germany}
\author{Orlando L.G. Peres}
\affiliation{Instituto de F\'isica Gleb Wataghin, Universidade Estadual de Campinas,
Rua S\'ergio Buarque de Holanda 777, Campinas, SP, Brazil}

\begin{abstract}
We use the 207.2-day JUNO spectrum to constrain a super-light sterile neutrino that mixes with the electron neutrino. We
identify analytically the four-neutrino solutions that reproduce the measured oscillations and then fit the JUNO data. If all
the parameters are free, a splitting of $\nu_4$ can play the role of the measured $\Delta m^2_{21}$ or $\Delta m^2_{31}$, and no
combination of parameters leads to an exclusion of $\sin^2\theta_{14}$ below 0.05. If the parameters of $\nu_1$, $\nu_2$ and $\nu_3$ are restricted to ranges around the standard ones and $\nu_4$ has a
subleading electron weight, JUNO excludes $\sin^2\theta_{14}\gtrsim\EdgeLo$--$\EdgeHi$ for $|\Delta m^2_{41}|=(0.2$--$1.7)\times10^{-3}\eVsq$. Near the solar
splitting, the limit depends on the sign of $\Delta m^2_{41}$.
\end{abstract}
\maketitle

\section{Introduction}

Super-light sterile neutrinos have mass splittings with the active states that are comparable to or smaller than the
standard ones. They have been discussed in connection with the solar $^8$B
spectrum~\cite{deHolanda:2003tx,deHolanda:2010am}, medium-baseline reactor
experiments~\cite{Bakhti:2013ora,Liao:2014ola,Divari:2016jos}, Borexino and KamLAND~\cite{Chen:2022zts}, and accelerator and
atmospheric neutrinos~\cite{deGouvea:2022kma,Chatterjee:2023qyr,Cabrera:2025qcs}. The Jiangmen Underground Neutrino
Observatory (JUNO) is well suited to test them, because at a baseline of about 53\,km it resolves the oscillations at both
the solar and the atmospheric frequencies~\cite{JUNO:2015zny,JUNO:2025gmd,JUNO:2026tap}. The first JUNO data were used in
Ref.~\cite{Flores:2026vbx} to constrain splittings around $(1$--$5)\times10^{-4}\eVsq$.

In this note, we present limits from the 207.2-day spectrum~\cite{JUNO:2026tap}. We identify the allowed solutions
analytically, compare our fit with the analysis of Ref.~\cite{Gonzalez-Garcia:2026tku}, in which all the parameters are free and
the sign of $\Delta m^2_{41}$ is marginalized, and then constrain the mixing of a state that is additional to the three
known ones, separately for each sign of $\Delta m^2_{41}$.

\section{Analytic solutions}

\begin{figure*}[t]
\centering
\includegraphics{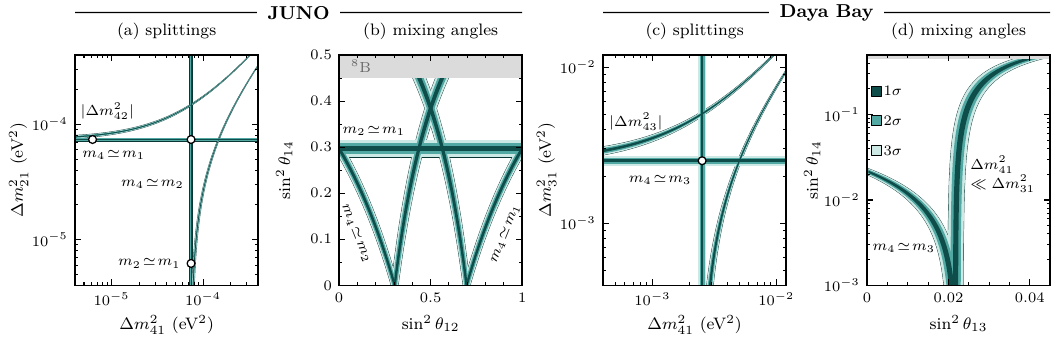}
\caption{Four-neutrino solutions that reproduce the oscillations measured by JUNO and Daya Bay. The colors show the $1$, $2$ and
$3\sigma$ ranges of $\Delta m^2_{\rm JN}=(7.388\pm0.078)\times10^{-5}\eVsq$ and
$\sJN=0.3036\pm0.0064$~\cite{JUNO:2026tap}, and of $\Delta m^2_{\rm DB}=\Delta m^2_{ee}=(2.519\pm0.060)\times10^{-3}\eVsq$ and
$\sin^22\theta_{13}=0.0851\pm0.0024$~\cite{DayaBay:2022orm}. (a), (c) Splittings, \cref{eq:dmJN,eq:dmDB}. Along the horizontal,
vertical and curved bands, the measured splitting is the one on the vertical axis, the one on the horizontal axis and the one in
the label, respectively. The dots mark the degenerate solutions. (b) Mixing angles at JUNO, \cref{eq:jn41,eq:jn42,eq:jn21}, with $|U_{e3}|^2$ from Daya Bay. (d) Mixing angles at Daya
Bay, \cref{eq:db}. The gray area, $0.45<\sts<0.55$, violates $|P_{ee}-P_{es}|\le|\cos2\theta_{14}|$~\cite{deHolanda:2019tuf} for
$P_{ee}\gtrsim0.21$ and $P_{es}\lesssim0.10$, motivated by the $^8$B data~\cite{SNO:2011hxd}. The inequality assumes incoherent propagation of the mass eigenstates and vanishing $\theta_{24}$ and $\theta_{34}$, and
neglects the regeneration in the Earth. The second branch of
\cref{eq:jn21}, $\sts\simeq0.68$, lies above the plotted range.}
\label{fig:branches}
\end{figure*}

With one sterile neutrino, the $\bar\nu_e$ survival probability in vacuum is
\begin{equation}
P_{\bar e\bar e}=1-4\sum_{1\le i<j\le4}|U_{ei}|^2|U_{ej}|^2\sin^2\!\left(\frac{\Delta m^2_{ji}L}{4E_\nu}\right),
\label{eq:prob}
\end{equation}
with $\Delta m^2_{ji}=m_j^2-m_i^2$. It depends only on the splittings and on the electron weights, which can be parameterized as
$|U_{e4}|^2=s_{14}^2$, $|U_{e3}|^2=c_{14}^2s_{13}^2$, $|U_{e2}|^2=c_{14}^2c_{13}^2s_{12}^2$ and
$|U_{e1}|^2=c_{14}^2c_{13}^2c_{12}^2$, with $s_{ij}\equiv\sin\theta_{ij}$ and $c_{ij}\equiv\cos\theta_{ij}$. Daya Bay measures the
atmospheric frequency, $\Delta m^2_{\rm DB}$, which with three neutrinos is
$\Delta m^2_{ee}=\cos^2\theta_{12}|\Delta m^2_{31}|+\sin^2\theta_{12}|\Delta m^2_{32}|$, within 1\% of $|\Delta m^2_{31}|$, and JUNO
also measures the slow solar one, $\Delta m^2_{\rm JN}$. If $|\Delta m^2_{41}|$ is of the order of the solar or atmospheric
splitting, these frequencies can be
\begin{align}
\Delta m^2_{\rm JN}&\simeq\left\{\Delta m^2_{21},\ |\Delta m^2_{41}|,\ |\Delta m^2_{42}|\right\},\label{eq:dmJN}\\
\Delta m^2_{\rm DB}&\simeq\left\{|\Delta m^2_{31}|,\ |\Delta m^2_{41}|,\ |\Delta m^2_{43}|\right\},\label{eq:dmDB}
\end{align}
which give the bands of \cref{fig:branches}(a) and (c). These are the families with $\nu_4$ near the solar or the
atmospheric splitting. They are not all the possibilities: when the labels of the states are permuted, other pairs can play
the same roles (\cref{sec:results}).
Away from a degeneracy between mass eigenvalues, $\nu_4$ may replace an active state whose electron weight vanishes.
At an exact degeneracy, two mass eigenstates act as a single one. In the data, the degeneracy is effective when the splitting of
the pair is below the resolution of the experiment, about $10^{-6}\eVsq$ for JUNO (\cref{sec:results}). For $m_4\simeq m_j$, the
data then fix only the sum of their weights,
\begin{equation}
W_j=|U_{ej}|^2+|U_{e4}|^2 .
\label{eq:Wj}
\end{equation}

The measured amplitudes determine the mixing angles of each solution. At Daya Bay,
\begin{equation}
|U_{e3}|^2=\sDB\quad\text{or}\quad W_3=\sDB,
\label{eq:db}
\end{equation}
for $|\Delta m^2_{41}|$ near the solar splitting, whose oscillations do not develop over the Daya Bay baselines, and for
$m_4\simeq m_3$, respectively, with $\sDB=0.0217\pm0.0006$ from the Daya Bay value of $\sin^22\theta_{13}$~\cite{DayaBay:2022orm}. With
$|U_{e3}|^2=\sDB$, the slow amplitude at JUNO gives
\begin{align}
m_4\simeq m_1:&\quad \sin^2\theta_{12}=\frac{(1-\sDB)\,\sJN}{c_{14}^2-\sDB}, \label{eq:jn41}\\
m_4\simeq m_2:&\quad \cos^2\theta_{12}=\frac{(1-\sDB)(1-\sJN)}{c_{14}^2-\sDB}, \label{eq:jn42}\\
m_2\simeq m_1:&\quad \sts=(1-\sDB)\,\sJN , \label{eq:jn21}
\end{align}
where $\sJN$ is the JUNO value of $\sin^2\theta_{12}$. These relations are exact in the corresponding mass-degeneracy limits, given the
identification of the measured splittings. The invariance under $\sJN\to1-\sJN$ gives a second branch in each
case. These solutions are shown in \cref{fig:branches}(b) and (d). For $m_4\simeq m_j$,
$\theta_{14}$ only changes how $W_j$ is shared between $\nu_j$ and $\nu_4$, and the reactor spectrum does not change for an exact
degeneracy, and it changes negligibly for $|\Delta m^2_{4j}|\lesssim10^{-6}\eVsq$ (\cref{sec:results}).

\section{Fit to the JUNO data}

We fit the published counts, read from the figure of Ref.~\cite{JUNO:2026tap}, with the GLoBES
simulation developed in Ref.~\cite{Cherchiglia:2026nsi}, which includes the eight reactor cores of Taishan and Yangjiang and two distant reactor complexes, the 156 bins of reconstructed
energy, and a $\chi^2$ with the covariance of the Daya Bay flux uncertainties and a 4\% normalization uncertainty. We change
four of its inputs: the energy resolution is $3.3\%/\sqrt{E/\mathrm{MeV}}\oplus1\%$, the prediction is normalized bin by bin
to the published spectrum without oscillations, which the collaboration obtains with the systematic parameters of its
three-neutrino fit, so that our fit inherits them, the backgrounds are fixed to the published ones, and the statistical
variance has the combined Neyman--Pearson form. Matter effects can change the spectrum at the percent
level~\cite{Li:2016txk} and are not included.

In the absence of a sterile neutrino, we obtain $\sin^2\theta_{12}=\FitThreeSsIO$ and $\Delta m^2_{21}=\FitThreeDm\times10^{-5}\eVsq$, close to
the values of the collaboration, 0.304 and $7.39\times10^{-5}\eVsq$~\cite{JUNO:2026tap}. The value of $\Delta m^2_{21}$ agrees within its uncertainty. The difference in
$\sin^2\theta_{12}$, about one standard deviation of the JUNO result, comes mostly from matter effects, which increase the
fitted $\sin^2\theta_{12}$ by about 0.004. The minimum is
$\chi^2_{3\nu,\min}=\FitThree$ in inverted ordering and $\FitNO$ in normal ordering. The four-neutrino minimum is lower by
$\FitGain$ for two additional parameters, an improvement of the fit that is not evidence for a sterile state. We define the limits by
$\chi^2_{4\nu}-\chi^2_{3\nu,\min}=5.99$, the nominal 95\% threshold used in Ref.~\cite{Gonzalez-Garcia:2026tku}, and profile over
$\theta_{12}$, $\theta_{13}$, $\Delta m^2_{21}$ and $\Delta m^2_{31}$. Each point is thus compared with the three-neutrino hypothesis, which is
contained in the four-neutrino model at $\theta_{14}=0$. We use this reference to compare directly with
Ref.~\cite{Gonzalez-Garcia:2026tku}, and, since $\chi^2_{3\nu,\min}>\chi^2_{4\nu,\min}$, it gives weaker limits than the global
minimum. With the global minimum, the threshold would be $\chi^2_{4\nu}-\chi^2_{3\nu,\min}=\FitThreshold$. The confidence levels are nominal: they
assume the asymptotic $\chi^2$ distribution, and are not calibrated with pseudo-experiments. The regularity conditions of Wilks' theorem
are not strictly satisfied, because the three-neutrino hypothesis lies at the physical boundary $\theta_{14}=0$, where
$\Delta m^2_{41}$ becomes unidentifiable, and because multiple degenerate solutions exist.

\begin{figure*}[t]
\centering
\includegraphics[width=\textwidth]{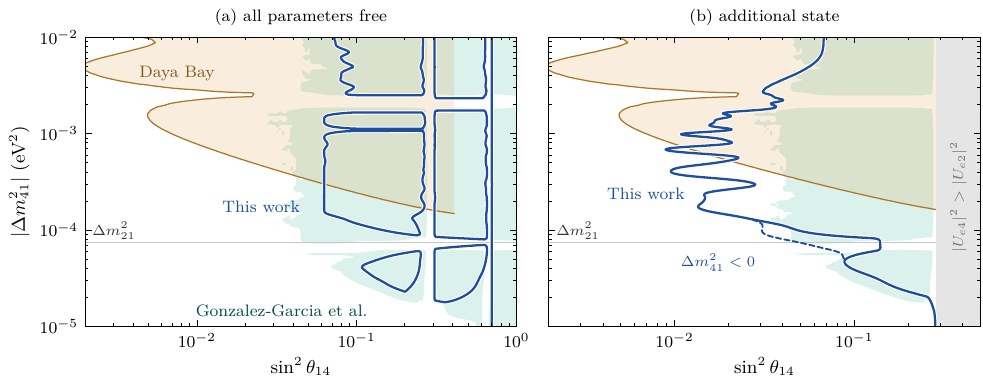}
\caption{Limits on a super-light sterile neutrino from the 207.2-day JUNO spectrum, with the nominal 95\% threshold
$\chi^2_{4\nu}-\chi^2_{3\nu,\min}=5.99$. The regions inside the closed blue lines and to the right of the open ones are excluded.
(a) All the oscillation parameters are free, including the signs of the splittings. (b) The parameters of $\nu_1$, $\nu_2$
and $\nu_3$ are restricted to the ranges of \cref{tab:ranges}, and $\nu_4$ is subleading, $|U_{e4}|^2<|U_{e2}|^2$, which is not possible in the
gray area. The solid line corresponds to $\Delta m^2_{41}>0$, and the dashed one shows the
limit for $\Delta m^2_{41}<0$ where the two differ. $\Delta\chi^2$ is averaged over a Gaussian of 5\% in $\Delta m^2_{41}$, which smooths the fringes narrower than
this; in (a), the smallest $\chi^2$ within 3.5\% is taken first, so that the average does not close the narrow openings. Above
$2\times10^{-4}\eVsq$, the drawn limit can therefore be stronger than the local one between two fringes, by up to a factor of 2
in $\sts$. In both
panels, the green region is the exclusion of Ref.~\cite{Gonzalez-Garcia:2026tku} from the same data, digitized from its
figure 2, and the amber region is computed within the observed Daya Bay $\chi^2$ map~\cite{DayaBay:2024nip}. The horizontal
line marks the three-neutrino $\Delta m^2_{21}$.}
\label{fig:limits}
\end{figure*}

The limits are computed on a grid of 367 values of $\sts$ between 0.002 and 0.999 and 750 values of $|\Delta m^2_{41}|$ between
$10^{-5}$ and $10^{-2}\eVsq$. At each point, the other parameters are minimized from random starting points, and each point is
then restarted from the solutions of its neighbors. A second set of starting points gives the same limits in
\cref{fig:limits}(b).

\section{Results}
\label{sec:results}

We obtain the limits under two hypotheses, which answer different questions. In the first one, all the parameters are free, and
we ask which values of $\sts$ are compatible with the JUNO data, whatever the role of $\nu_4$. In the second one, we restrict the
parameters of the three standard mass eigenstates to broad ranges motivated by their conventional identification, require the
fourth state to have a subleading electron weight relative to $\nu_2$, and ask how much it can mix. The data, the
$\chi^2$ and the threshold are the same in both cases. At each point of the plane, we minimize $\chi^2$ over the other four
parameters, and only their ranges and the conditions listed in \cref{tab:ranges} differ. These ranges are sharp cuts, and no value inside them
is preferred. They are much wider than the experimental uncertainties, so that they do not constrain the parameters beyond
what the data determine.

\begin{table}[b]
\caption{Ranges of the parameters that are profiled in the two panels of \cref{fig:limits}.}
\label{tab:ranges}
\begin{ruledtabular}
\begin{tabular}{lcc}
 & (a) all free & (b) additional state\\
\colrule
$\sin^2\theta_{12}$ & 0--1 & 0.2--0.4\\
$\sin^2\theta_{13}$ & 0--1 & $\le0.12$\\
$\Delta m^2_{21}$ (eV$^2$) & $10^{-6}$--1 & $(2$--$20)\times10^{-5}$\\
$|\Delta m^2_{31}|$ (eV$^2$) & $10^{-6}$--1 & $(1.8$--$2.8)\times10^{-3}$\\
Sign of $\Delta m^2_{31}$ & free & free\\
Sign of $\Delta m^2_{41}$ & free & fixed\\
$|U_{e4}|^2$ & free & $<|U_{e2}|^2$\\
\end{tabular}
\end{ruledtabular}
\end{table}

\begin{figure*}[t]
\centering
\includegraphics[width=\textwidth]{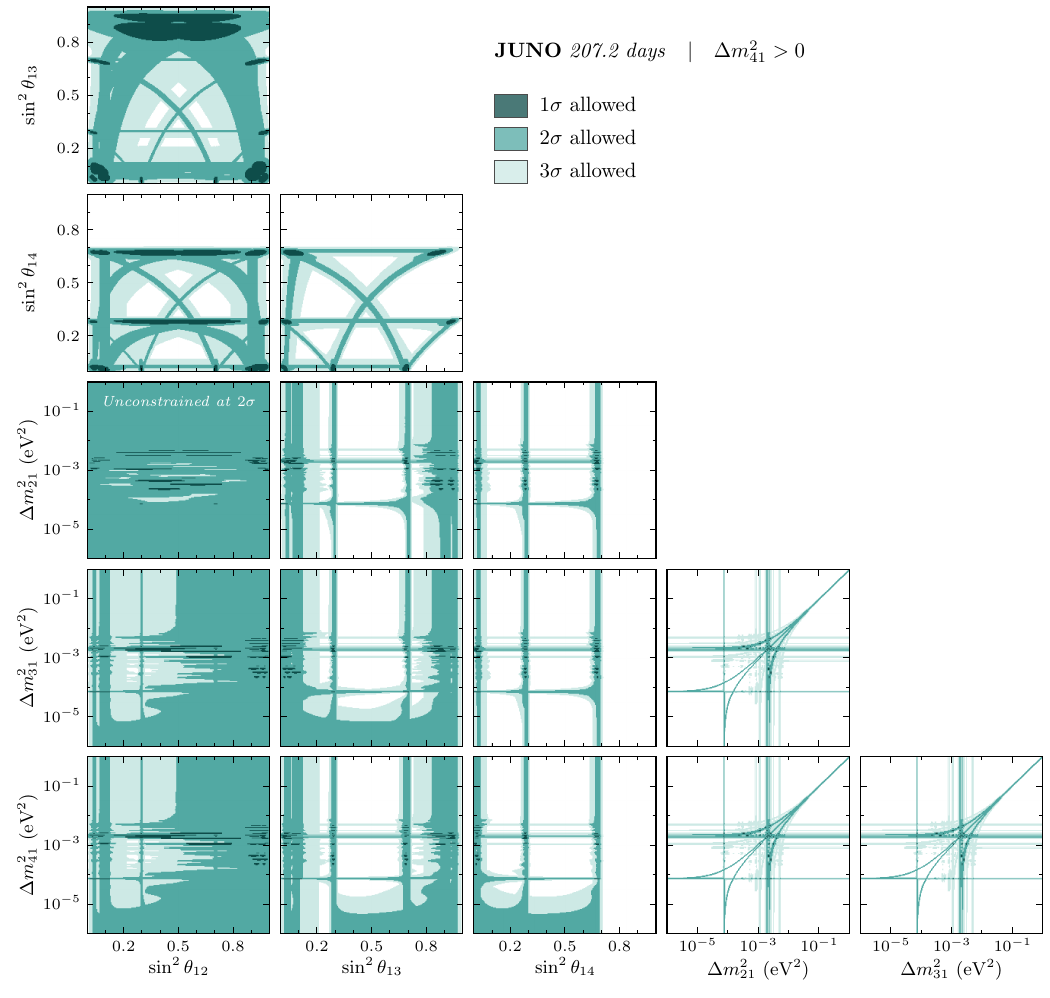}
\caption{Two-dimensional projections of $\Delta\chi^2$ for the 207.2-day JUNO data with all the parameters free and
$\Delta m^2_{21}$, $\Delta m^2_{31}$ and $\Delta m^2_{41}$ positive. The shades show the regions allowed at $1$, $2$ and $3\sigma$ for two
degrees of freedom, with $\Delta\chi^2$ taken with respect to the four-neutrino minimum. The $2\sigma$ contours in the left
column span the full scanned range of each mass splitting.}
\label{fig:corner}
\end{figure*}

\Cref{fig:limits}(a) shows the result with all the parameters free. The signs of the splittings are also free. The
limit is then the same for both signs of $\Delta m^2_{41}$, because the probability does not change if all the splittings are
reversed. The excluded region is similar to the one of Ref.~\cite{Gonzalez-Garcia:2026tku}, which also includes both signs, with our limit slightly weaker at small mixing, and confirms their result with an independent
simulation. In \cref{fig:limits}(a), the boundaries of the excluded regions are set by solutions in which one of the first
three states has a negligible electron weight and $\nu_4$ takes its place. These solutions appear in the projections of all the
parameters, \cref{fig:corner}, given in Appendix~\ref{app:corner}. These solutions produce the allowed bands at $\sts\simeq0.30$ and
0.68, where $\nu_4$ belongs to the solar pair, and place the left edge at $\sts\simeq\EdgeFull$, the largest weight of the
atmospheric state that JUNO alone allows. The opening at $|\Delta m^2_{41}|\simeq|\Delta m^2_{31}|$ has the same origin, with the
labels permuted: $\nu_3$ and $\nu_4$ form the solar pair, with $|\Delta m^2_{43}|$ equal to the measured solar splitting, while
$\nu_1$ and $\nu_2$ share the small weight of the standard $\nu_3$, and $\Delta m^2_{21}$ is then unconstrained. In these
solutions, $\nu_4$ is one of the states that produce the oscillations measured by JUNO.

\Cref{fig:limits}(b) shows the limit on an additional state as a subleading effect. With three neutrinos in vacuum, the probability does not change
under $\theta_{12}\to\pi/2-\theta_{12}$ together with $\Delta m^2_{31}\to-\Delta m^2_{32}$, so that JUNO alone does not distinguish
the octants of $\theta_{12}$. The range $0.2<\sin^2\theta_{12}<0.4$ is a hypothesis motivated by the standard analysis of solar
neutrinos~\cite{SNO:2011hxd}, not the result of a four-neutrino fit of solar data. We also require $|U_{e4}|^2<|U_{e2}|^2$, so that
$\nu_4$ cannot take the place of one of the solar states. It can still take the place of $\nu_3$, with
$|\Delta m^2_{41}|\simeq|\Delta m^2_{31}|$, $\sts\simeq\sDB$ and $\theta_{13}\simeq0$; this copy has the $\chi^2$ of the
three-neutrino fit and lies in the allowed region, below the limit. Without the condition $|U_{e4}|^2<|U_{e2}|^2$, copies of the three-neutrino solution satisfy
the other ranges at $|\Delta m^2_{41}|\simeq\Delta m^2_{21}$, with $\sts\simeq0.3$ or 0.4--0.7: there, either $\nu_2$ has a negligible
weight, or $\nu_2$ and $\nu_4$ together carry the larger weight of the solar pair. We consider both mass orderings and keep the one
with the smaller $\chi^2$, which gives the more conservative limit, and we treat the two signs of $\Delta m^2_{41}$ separately. The
bands and the opening at the atmospheric splitting disappear, and JUNO excludes $\sts\gtrsim\EdgeLo$--$\EdgeHi$ for
$|\Delta m^2_{41}|=(0.2$--$1.7)\times10^{-3}\eVsq$, for both signs. The limit oscillates with the splitting because JUNO resolves
the individual fringes. For splittings below about $5\times10^{-4}\eVsq$, this limit is stronger than the one from Daya Bay. The
improvement with respect to the first case comes from the assumed hypothesis, not from the data or the statistical criterion.

One opening remains, at $\Delta m^2_{41}\simeq\Delta m^2_{21}$, where $\nu_4$ is degenerate with $\nu_2$. JUNO then measures only
the sum of their weights, $W_2\simeq0.30$. The sterile neutrino can take a part of it, less than half because it is subleading, and
the opening closes at $\sts\simeq0.14$. In \cref{fig:limits}(a), it extends to 0.7, because the pair can also have the larger
weight of the two solar states. For $\Delta m^2_{41}\simeq-\Delta m^2_{21}$, there is no active state with the mass of $\nu_4$. The
new splitting would be visible, and JUNO excludes $\sts\gtrsim0.05$. At the lowest splittings in the figure, $\nu_4$ approaches
$\nu_1$ instead, and the data no longer constrain the mixing: the limit is then set by the condition $|U_{e4}|^2<|U_{e2}|^2$, for
both signs.

The degenerate solutions of \cref{fig:branches} remain allowed in both cases. To quantify this, we vary the splitting of the
pair at fixed weights, with $\sts$ between 0.011 and 0.06. We find that $\chi^2$ changes by less than $\BranchSmall$ for
$|\Delta m^2_{4j}|\le10^{-6}\eVsq$, so that JUNO does not constrain how $W_j$, \cref{eq:Wj}, is shared for smaller splittings. Other data
are required for this purpose, such as those on solar neutrinos, which are sensitive to much smaller splittings.

\section{Conclusions}

We have constrained super-light sterile neutrinos with the 207.2-day JUNO spectrum. With all the parameters free, the limits
are determined by solutions where $\nu_4$ replaces one of the known states, in agreement with the analytic branches and with
Ref.~\cite{Gonzalez-Garcia:2026tku}. For an additional state, JUNO excludes $\sts\gtrsim\EdgeLo$--$\EdgeHi$ between the solar
and the atmospheric splittings. Near the solar splitting, mixing up to $\sts\simeq0.14$ is allowed only if the new state is heavier than $\nu_1$ and
degenerate with $\nu_2$. The mixing of a sterile neutrino degenerate with an active state remains free, because reactors measure only the sum of the two
electron weights.

\textit{Note added.}---While this study was being completed, Ref.~\cite{Gonzalez-Garcia:2026tku} appeared with an analysis of
the same data. Our analysis was developed independently, and the two results agree where they can be compared.

\vspace{0pt plus 1fil}
\begin{acknowledgments}
We thank Joachim Kopp for fruitful discussions and Pedro Pasquini for his contributions to the development of the JUNO
simulation. G.A.N. acknowledges support from FAPESP through the Ph.D. scholarship No.~2024/01465-1 and the BEPE research
internship scholarship No.~2026/02786-1. O.L.G.P. acknowledges support from CNPq under Grant No.~306405/2022-9.
\end{acknowledgments}

\vspace{0.4cm}
\appendix
\section{Projections of the four-neutrino fit}
\label{app:corner}

\Cref{fig:corner} shows the two-dimensional projections of the fit with all the parameters free. In each panel, we minimize
$\chi^2$ over the other four parameters, with the three splittings positive. This choice does not exclude any spectrum, because in
vacuum a solution with a negative splitting has the same survival probability as one with positive splittings and permuted
labels. The permuted splittings can leave the scanned range, $10^{-6}$--$1\eVsq$, but in these regimes the sensitivity of the JUNO
spectrum to the corresponding splittings is strongly suppressed.

The bands follow the analytic solutions of \cref{fig:branches}. In the $(\sin^2\theta_{12},\sts)$ plane, those that start at
$\sin^2\theta_{12}\simeq0.3$ and 0.7 for $\theta_{14}\to0$ correspond to \cref{eq:jn41,eq:jn42}, and the horizontal one at
$\sts\simeq0.3$ to \cref{eq:jn21}. Copies of the three-neutrino solution lie below the two-parameter $2\sigma$ threshold and
extend across the scanned range of each mass splitting. The mixing is limited to $\sts\lesssim0.7$, the largest weight that a state of the
solar pair can have.

Since the labels of the mass eigenstates are not fixed, each solution appears in several equivalent copies. For this reason,
the $(\sin^2\theta_{12},\Delta m^2_{21})$ plane is almost entirely allowed at $2\sigma$, although JUNO determines the solar
oscillation precisely. In most of this plane, $\nu_3$ and $\nu_4$ form the solar pair, while $\nu_1$ and $\nu_2$ only share the
small remaining weight. The ranges of \cref{fig:limits}(b) remove these copies.

\bibliography{references}
\end{document}